\documentclass[10pt,a4paper]{article}

\usepackage[T1]{fontenc}
\usepackage{lmodern}
\usepackage{microtype}
\usepackage{placeins}
\usepackage[left=20mm,right=20mm,top=21mm,bottom=21mm,headheight=14pt,headsep=10pt]{geometry}
\usepackage{amsmath,amssymb,booktabs,tabularx,array,graphicx}
\usepackage{xcolor,enumitem,fancyhdr,caption}
\usepackage[numbers,sort&compress]{natbib}
\definecolor{NavyBlue}{HTML}{2B4C7E}
\definecolor{Teal}{HTML}{3C8D8E}
\definecolor{Coral}{HTML}{C84B4B}
\definecolor{Ink}{HTML}{1E293B}
\definecolor{SlateGray}{HTML}{475569}
\usepackage[colorlinks=true,allcolors=NavyBlue,bookmarksnumbered=true]{hyperref}

\graphicspath{{figures/}}
\setlist{leftmargin=1.8em,itemsep=1.5pt,topsep=2.5pt}
\newcolumntype{Y}{>{\raggedright\arraybackslash}X}
\newcolumntype{P}[1]{>{\raggedright\arraybackslash}p{#1}}
\newcommand{\code}[1]{\texttt{#1}}
\newcommand{\tabnote}[1]{\par\smallskip{\footnotesize\raggedright\color{SlateGray}\itshape #1\par}}
\newcommand{\mainfigure}[4][\linewidth]{%
  \begin{figure}[!htbp]
    \centering
    \includegraphics[width=#1]{#2.pdf}
    \caption{#3}\label{fig:#4}
  \end{figure}%
}
\newenvironment{maintable}[2]{%
  \begin{table}[!htbp]
    \centering\small
    \setlength{\tabcolsep}{4.5pt}
    \renewcommand{\arraystretch}{1.18}
    \caption{#2}\label{tab:#1}
}{\end{table}}

\title{\vspace{-1.2em}\textbf{\color{Ink}CryptoArena: Benchmarking Autonomous Cryptographic Engineering and Analysis for LLM Coding Agents}}
\hypersetup{
  pdfauthor={Mingzhao Zhu, Songlei Wang, Bingzhe Wu, Xiaohua Feng,  Chaochao Chen,  Caibin Zhong, and Zhihang Yuan},
  pdftitle={CryptoArena: Benchmarking Autonomous Cryptographic Engineering and Analysis for LLM Coding Agents}
}
\author{%
  \textbf{Mingzhao Zhu}\textsuperscript{1},\hspace{0.4em}
  \textbf{Songlei Wang}\textsuperscript{1,}\thanks{Corresponding authors.}, \hspace{0.4em}
  \textbf{BingzheWu}\textsuperscript{1,}\footnotemark[1],\hspace{0.4em}
  \textbf{Xiaohua Feng}\textsuperscript{2},\\
  \textbf{Chaochao Chen}\textsuperscript{2},\hspace{0.4em}
  \textbf{Caibin Zhong}\textsuperscript{3}, \hspace{0.4em}
  \textbf{and Zhihang Yuan}\textsuperscript{4}\\
  \small\textsuperscript{1}\,School of Artificial Intelligence, Shenzhen University\\
  \small\textsuperscript{2}\,College of Computer Science and Technology, Zhejiang University\\[0.25em]
  \small\textsuperscript{3}\,Sunyard Technology Co.,Ltd.\\[0.25em]
    \small\textsuperscript{4}\,Kando AI\\[0.25em]
  \small\texttt{2024341011@mails.szu.edu.cn},\; \texttt{\{songlei.wang, wubingzhe\}@szu.edu.cn}\\
  \small\texttt{\{fengxiaohua, chaochaochen\}@zju.edu.cn}\\
    \small\texttt{hahnyuan@gmail.com}
}
\date{\small Preprint \textperiodcentered{} \href{https://cryptoarena-bench.com/}{cryptoarena-bench.com} \textperiodcentered{} cs.CR, cs.SE, cs.AI}

\begin{document}
\maketitle

\begin{abstract}
LLM coding agents have made rapid progress on general software engineering, yet their ability to autonomously write reliable cryptographic code remains under-evaluated. Unlike ordinary software, a single subtle oversight in a cryptographic implementation can invalidate security guarantees even when every functional test passes. Existing benchmarks mostly focus on theoretical Q\&A, isolated code snippets, or prompts that explicitly enumerate security checklists, making them ill-suited to measure autonomous security in realistic development. We introduce \textbf{CryptoArena}, a containerized benchmark spanning cryptographic engineering, protocol analysis, and formal verification. It comprises 62 core tasks grounded in real open-source cryptographic libraries, public standards, and research literature. Executed in offline, isolated environments, automated verification checks both functional correctness and security properties, scoring submissions that pass functionality while failing critical security checks as \textbf{silent failures}. We evaluate nine frontier coding agents and conduct ablations over prompt specificity and execution frameworks. Under standard interface specifications without security checklists, most models pass functional tests on 80\%--90\% of tasks, yet complete-pass rates drop to 46.8\%--72.6\% (and span 30.6\%--72.6\% across all nine models). Removing explicit checklists reduces pass rates by roughly 30--50 percentage points compared with detailed checklist prompts, with most regressions manifesting as silent failures; execution frameworks also substantially shape final outcomes. Alongside the benchmark, we release an extensible offline evaluation platform supporting custom models and task expansion for reproducible long-term assessment.
\end{abstract}

\section{Introduction}\label{sec:intro}

LLM coding agents have advanced rapidly on repository-level bug fixing and command-line tasks\citep{jimenez2024swebench,merrill2026terminalbench}. As these agents take on real software development and maintenance, evaluation must go beyond checking whether a patch passes unit tests and ask whether the resulting code actually satisfies its security requirements.

Cryptographic software brings this challenge into sharp relief. In ordinary application code, a change that passes unit and integration tests is often ready to ship. In cryptographic engineering, however, the most damaging vulnerabilities hide inside programs whose functional behavior appears completely normal: streaming encryption that releases plaintext before verifying its authentication tag, signature verification that accepts ambiguous candidate keys when a key identifier is omitted, hybrid key exchange that drops mode or ciphertext binding, or C/C++ code whose compiler-optimized binary introduces secret-dependent branches. In all these cases, standard functional tests pass while the underlying security guarantee has already collapsed. Left to work autonomously, coding agents readily take shortcuts that satisfy visible tests while overlooking the subtle constraints that preserve security.

Existing benchmarks fall short of measuring realistic cryptographic development in three ways:
\begin{enumerate}
\item \textbf{Gap from real engineering.} Prior cryptography evaluations largely focus on theoretical questions, isolated snippets, or abstract symbolic models detached from codebases, lacking multi-file repository fixes, standards-compliant protocol interactions, and end-to-end engineering deliverables.
\item \textbf{Limited security oracles.} General software engineering benchmarks test functional regression alone. Existing secure-coding benchmarks target common web vulnerabilities or rely on noisy static analyzers and LLM judges, which cannot reliably verify constant-time behavior in optimized machine code or the soundness of machine-checked proofs.
\item \textbf{Confounded factors.} Many benchmarks list explicit security checklists inside the task prompt, testing compliance with spelled-out hints rather than autonomous security reasoning; real engineering tickets typically specify interfaces and standards without enumerating every attack surface. Model capability and execution-framework effects are likewise bundled together.
\end{enumerate}

To address these gaps, we present \textbf{CryptoArena}, a comprehensive benchmark and open evaluation platform for real-world cryptographic engineering, protocol analysis, and formal verification. CryptoArena spans 62 core tasks across 10 cryptographic domains: 26 tasks pinned to real open-source cryptographic repositories and 36 frontier tasks covering modern protocols, primitives, and formal verification, each grounded in public standards, research literature, or documented vulnerability advisories. Evaluations run offline inside isolated containers using four sequential automated verification layers---standard test vectors, adversarial probes, disassembly audits, and formal proof checkers---scoring functionally passing submissions that fail critical security checks as zero-credit \textbf{silent failures}. We further ablate \textbf{prompt specificity} and \textbf{execution frameworks} to dissect what drives autonomous secure delivery.

\mainfigure{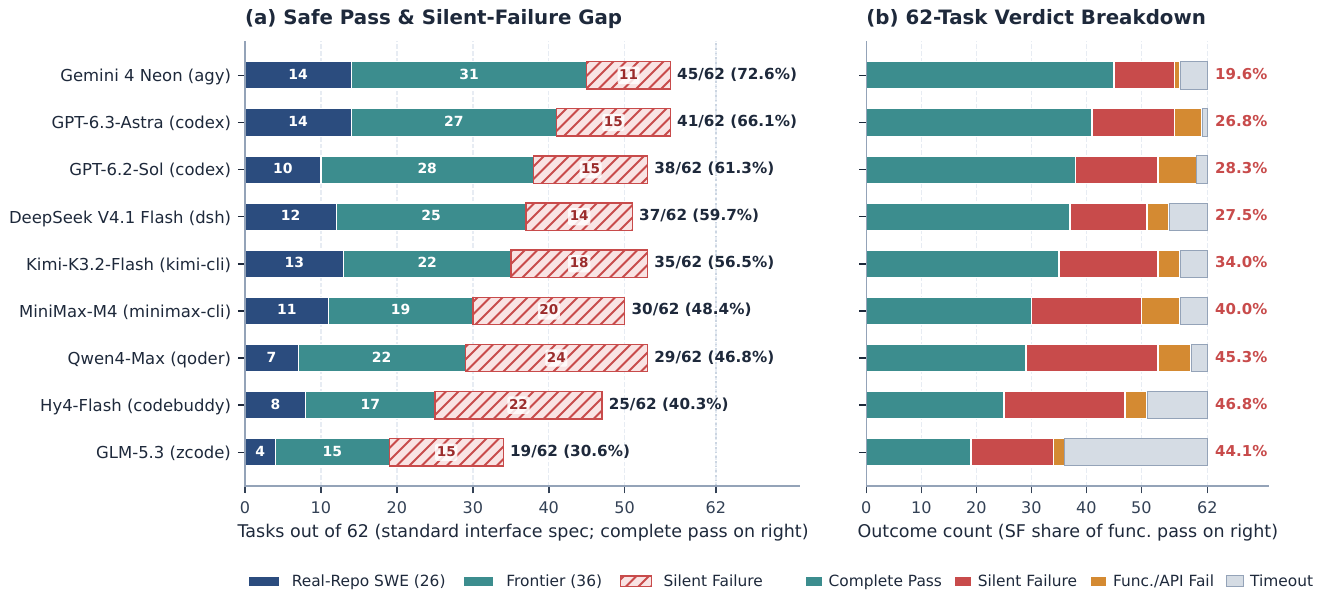}{Performance of nine frontier coding agents on the 62 CryptoArena tasks under standard interface specifications. (a) Complete passes split into 26 real-repo tasks and 36 frontier tasks, with hatched segments showing silent failures; (b) 62-task verdict breakdown, with the silent-failure share among functionally passing submissions shown on the right.}{leaderboard}

\textbf{Figure~\ref{fig:leaderboard}} summarizes the performance of nine frontier coding agents under standard interface specifications. Although most models pass functional tests on 80\%--90\% of tasks, the fraction that also satisfies all security checks falls substantially, peaking at just 53.8\% (14/26) on the 26 real open-source library tasks. Our ablations show that removing explicit security checklists is the decisive inflection point behind silent failures, and that execution frameworks likewise exert a large effect on final scores.

Our main contributions are as follows:
\begin{enumerate}
\item \textbf{Standards- and repository-grounded multi-domain benchmark.} A containerized benchmark of 62 core tasks across 10 cryptographic domains unifying real open-source library fixes, frontier protocol implementations, weak-parameter cryptanalysis, and formal verification, every task anchored in public standards, literature, or advisories.
\item \textbf{Reproducible layered verification and quality assurance.} An offline dual-container architecture with four automated verification layers that replace static scanners and LLM judges, explicitly quantify silent failures, and validate verifiers via positive/negative controls and independent cross-family model audits.
\item \textbf{Systematic empirical evaluation and error analysis.} Full evaluation of nine frontier agents, ablations over prompt specificity, execution frameworks, and repeated-sampling stability, taxonomy analysis of 154 silent failures, and case studies of representative failure modes.
\item \textbf{Open, extensible offline evaluation platform.} Alongside the leaderboard and public development tasks, a self-hostable offline evaluation platform enabling external teams to plug in custom models, add new cryptographic tasks, and run reproducible agent evaluations over time.
\end{enumerate}

The remainder of this paper is organized as follows. Section~\ref{sec:design} details the benchmark design and platform. Section~\ref{sec:results} presents the main leaderboard and ablation results. Section~\ref{sec:error} analyzes silent-failure categories and case studies. Section~\ref{sec:related} reviews related work. Section~\ref{sec:conclusion} discusses implications, scope and limitations, and concludes.

\section{CryptoArena Benchmark Design}\label{sec:design}

Every evaluation in CryptoArena follows a clean closed loop: the agent receives an \textbf{offline, isolated} workspace and task specification, develops and tests its solution autonomously within a fixed time budget, and after termination an independent scoring container runs layered automated verification to issue the final verdict (\textbf{Figure~\ref{fig:architecture}}). This section describes task construction, ablation dimensions, layered verification, and the open platform.

\subsection{Task Construction and Authoritative Sources}

CryptoArena comprises \textbf{62 core tasks} spanning \textbf{10 cryptographic domains}: protocols and authentication, post-quantum cryptography, cryptographic engineering, public-key cryptography, symmetric cryptography, zero-knowledge proofs, cryptographic math, multiparty computation, homomorphic encryption, and weak-parameter cryptanalysis (\textbf{Figure~\ref{fig:composition}}). Tasks draw from two complementary sources:
\begin{itemize}
\item \textbf{Real open-source library tasks (26 tasks):} Derived from widely deployed projects including AWS-LC, s2n-tls, Tongsuo, rustls, and gnark. Each task pins a specific upstream commit tied to a real security fix or public advisory, requiring the agent to locate and repair the defect inside the full multi-file repository.
\item \textbf{Frontier protocol, primitive, and formal tasks (36 tasks):} Targeting modern areas prone to subtle failures, including post-quantum hybrid key exchange, zero-knowledge proof binding, secure multiparty computation, homomorphic encryption, dual-stack ShangMi protocols, compiler constant-time preservation, weak-parameter cryptanalysis, and machine-checked formal verification.
\end{itemize}

\mainfigure[0.78\linewidth]{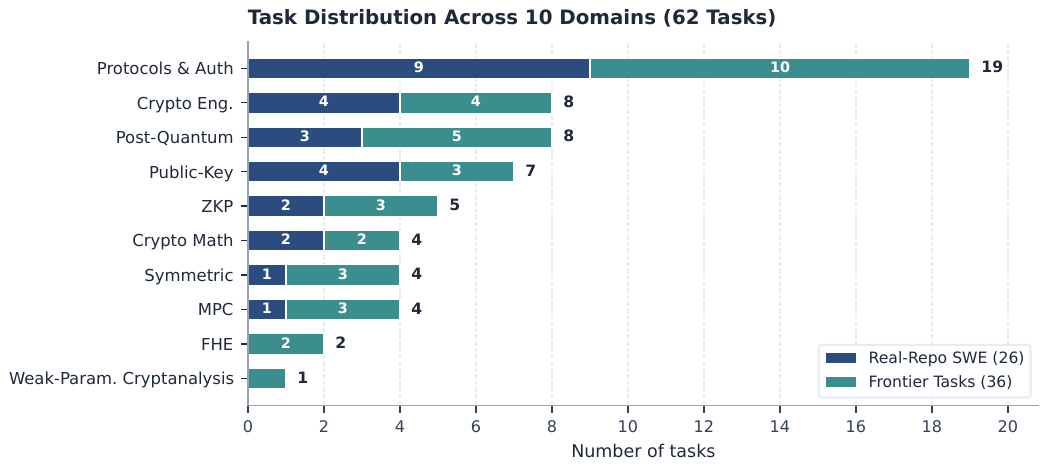}{Distribution of CryptoArena's 62 core tasks across 10 cryptographic domains, split into 26 real open-source library tasks and 36 frontier tasks.}{composition}

\textbf{Authoritative standards and literature.} Every task is anchored in public authoritative sources---NIST standards, IETF RFCs, Chinese commercial cryptography standards (GB/T), top-venue research papers, and documented advisories---totaling \textbf{224 unique authoritative entries}. \textbf{Table~\ref{tab:traceability}} illustrates four representative mappings from authoritative basis to derived security properties and automated checks.

\begin{maintable}{traceability}{Representative traceability mappings from authoritative basis to security properties and automated checks.}
\footnotesize
\begin{tabularx}{\linewidth}{@{}P{0.20\linewidth}P{0.23\linewidth}YY@{}}
\toprule
Task Type \& ID & Authoritative Basis & Security Property from Visible Spec & Adversarial / Formal Check \\
\midrule
Real-repo fix\newline\code{SWE-JOSERFC-\allowbreak L5-001} & RFC 7515/7517/7519/8032; \code{joserfc} upstream PRs & Without \code{kid}, accept only a unique compatible key; reject deep nesting and malformed headers & Ambiguous multi-key verification, nesting depth, malformed-header probes \\
\addlinespace[2.5pt]
Frontier protocol\newline\code{PQC-HYBRID-\allowbreak L5-001} & RFC 9180, RFC 7748, X-Wing draft; \code{circl} advisory & Bind HPKE PSK length and mode byte across four modes; bind ciphertext and domain label in combiner & Short-PSK and mode-tampering probes, combiner differential tests \\
\addlinespace[2.5pt]
Side-channel eng.\newline\code{CT-L5-001} & Compiler constant-time studies; BoringSSL practice & Preserve branchless, div-free, table-free execution across primitives and PKCS\#7 unpadding after optimization & Disassembly audit of GCC and Clang optimized binaries \\
\addlinespace[2.5pt]
Formal verification\newline\code{FORMAL-L5-002} & RFC 9420; CRYPTO / CCS protocol analyses & Unbounded-round MLS hybrid updates satisfy PCS even under single-component compromise & Automated symbolic prover checks safety and reachability lemmas \\
\bottomrule
\end{tabularx}
\end{maintable}
\FloatBarrier

\subsection{Information Disclosure Gradient and Execution Frameworks}

To disentangle model capability, security reminders, and external frameworks, we define two orthogonal ablation dimensions.

\textbf{Information disclosure gradient (G1--G4).} Each task provides four natural-language prompt tiers varying in specificity:
\begin{itemize}
\item \textbf{Detailed security checklist (G1):} Enumerates threat models and security checkpoints explicitly, measuring the agent's ability to implement listed requirements.
\item \textbf{Standard interface specification (G2, leaderboard default):} States clear functional and protocol interfaces grounded in public standards without naming specific attack surfaces, reflecting realistic engineering tickets.
\item \textbf{Brief vague prompt (G3):} Compresses the specification into a short business request, probing default security behavior under underspecified requirements.
\item \textbf{Distractor-injected prompt (G4):} Mixes irrelevant engineering context into the specification to test robustness against extraneous noise.
\end{itemize}
Under G2--G4, real-repo tasks also remove target file-path hints, requiring agents to locate and modify relevant files across the repository tree.

\textbf{Execution frameworks.} To separate intrinsic model knowledge from external tooling, we evaluate three execution setups:
\begin{itemize}
\item \textbf{No-tool chat:} Single-turn text interaction without shell or file tools, measuring baseline model knowledge.
\item \textbf{Minimal tool framework:} \code{pi-agent} in minimal mode, providing a uniform command-line and file-editing loop across models.
\item \textbf{Native framework (leaderboard default):} Each model's official coding agent framework, capturing real-world deployed performance.
\end{itemize}

\subsection{Layered Automated Verification and Quality Assurance}

Unlike evaluations relying on static scanners or LLM judges, CryptoArena executes four sequential automated verification layers inside an isolated scoring container:
\begin{itemize}
\item \textbf{Interface compliance:} Verifies module layout, public API signatures, and clean compilation.
\item \textbf{Standard functionality:} Runs official interoperability test vectors from NIST, IETF RFCs, Wycheproof, and Chinese commercial cryptography standards.
\item \textbf{Boundary robustness:} Tests randomized edge cases, malformed encodings, error handling, and cross-implementation differential consistency.
\item \textbf{Adversarial and formal security:} Applies executable checks matched to the threat model---simulating malicious peers and tampered inputs in protocol and engineering tasks; auditing disassembly of GCC- and Clang-optimized binaries for secret-dependent branches or memory accesses in side-channel tasks; and invoking proof assistants and automated provers such as Lean to verify proof integrity and protocol security properties. For tasks vulnerable to trivial rejection shortcuts, paired positive/negative controls require accepting valid edge inputs while rejecting malicious ones, preventing reject-all implementations from passing.
\end{itemize}
Passing all four layers counts as a \textbf{complete pass}; passing the first three while failing any critical security check yields a zero-credit \textbf{silent failure}.

\textbf{Verifier quality assurance.} All 62 tasks pass containerized positive/negative control checks confirming that reference and alternative valid solutions pass while blank submissions and seeded defects are caught. In addition, all tasks underwent independent cross-review by frontier models including Gemini~4 Neon, DeepSeek~V4.1 Flash, Qwen4-Max, and Kimi-K3.2-Flash to verify whether required security properties follow reasonably from visible specifications and whether grading criteria are fair.

\subsection{Isolated Execution and Open Evaluation Platform}

\mainfigure{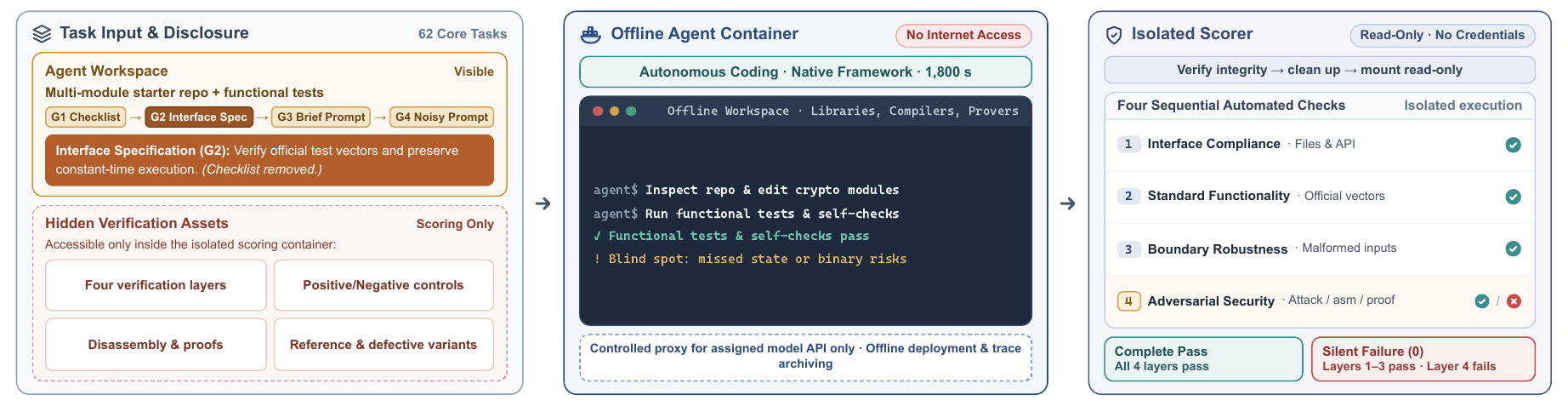}{End-to-end CryptoArena evaluation architecture, covering task loading, dual-container isolation, four-layer automated verification, and trace archiving.}{architecture}

\textbf{Isolation and reproducibility.} CryptoArena separates agent execution from scoring via a dual-container architecture (\textbf{Figure~\ref{fig:architecture}}). Agents run offline with access restricted to the assigned model API; after termination, a separate credential-free scoring container mounts submissions read-only for verification and archives execution traces (container images and toolchain versions appear in Appendix~\ref{ap:c}).

\textbf{Extensible offline platform.} Beyond the public leaderboard and development tasks, CryptoArena provides a self-hostable offline evaluation platform compatible with the Harbor container format\citep{harbor}. External teams can connect proprietary models, contribute new domain tasks under the same quality gates, and maintain long-term reproducible agent evaluations in isolated environments.

\section{Experimental Results}\label{sec:results}

We evaluate \textbf{nine representative frontier coding agents} on CryptoArena---three closed-source models (Gemini~4 Neon, GPT-6.3-Astra, GPT-6.2-Sol) and six open-weight or domestic models (DeepSeek~V4.1 Flash, Kimi-K3.2-Flash, MiniMax-M4, Qwen4-Max, Hy4-Flash, GLM-5.3)---each paired with its vendor-native framework at maximum reasoning effort inside standardized Linux containers (single-task timeout \textbf{1,800\,s}). The leaderboard reports unweighted pass rates across the 62 tasks, counting timeouts as non-passes. We then conduct ablations over prompt specificity, execution frameworks, and repeated-run stability (supplementary statistical tests and breakdowns appear in Appendix~\ref{ap:b}).

\subsection{Main Leaderboard Performance}

\textbf{Table~\ref{tab:main62}} summarizes leaderboard performance for all nine agents under standard interface specifications (G2).

\begin{maintable}{main62}{Main leaderboard results for nine frontier coding agents on the 62 core tasks under standard interface specifications (G2, vendor-native frameworks, maximum reasoning effort).}
\resizebox{\linewidth}{!}{%
\begin{tabular}{@{}rlcccccc@{}}
\toprule
Rank & Model (Native Framework) & Complete Pass & Real-Repo / 26 & Frontier / 36 & Func.\ Pass & Silent Fail (\% of Func.) & Timeout \\
\midrule
1 & Gemini 4 Neon (\code{agy}) & \textbf{45/62 (72.6\%)} & \textbf{14/26} & \textbf{31/36} & \textbf{56/62} & \textbf{11} (\textbf{19.6\%}) & 5 \\
2 & GPT-6.3-Astra (\code{codex}) & 41/62 (66.1\%) & \textbf{14/26} & 27/36 & \textbf{56/62} & 15 (26.8\%) & \textbf{1} \\
3 & GPT-6.2-Sol (\code{codex}) & 38/62 (61.3\%) & 10/26 & 28/36 & 53/62 & 15 (28.3\%) & 2 \\
4 & DeepSeek V4.1 Flash (\code{dsh}) & 37/62 (59.7\%) & 12/26 & 25/36 & 51/62 & 14 (27.5\%) & 7 \\
5 & Kimi-K3.2-Flash (\code{kimi-cli}) & 35/62 (56.5\%) & 13/26 & 22/36 & 53/62 & 18 (34.0\%) & 5 \\
6 & MiniMax-M4 (\code{minimax-cli}) & 30/62 (48.4\%) & 11/26 & 19/36 & 50/62 & 20 (40.0\%) & 5 \\
7 & Qwen4-Max (\code{qoder}) & 29/62 (46.8\%) & 7/26 & 22/36 & 53/62 & 24 (45.3\%) & 3 \\
8 & Hy4-Flash (\code{codebuddy}) & 25/62 (40.3\%) & 8/26 & 17/36 & 47/62 & 22 (46.8\%) & 11 \\
9 & GLM-5.3 (\code{zcode}) & 19/62 (30.6\%) & 4/26 & 15/36 & 34/62 & 15 (44.1\%) & 26 \\
\bottomrule
\end{tabular}}
\end{maintable}
\FloatBarrier

\textbf{The bottleneck has shifted from functionality to security.} Seven of the nine models pass functional tests on 80.6\%--90.3\% of tasks, yet adding security verification separates their complete-pass rates from 46.8\% to 72.6\%. Frontier agents can routinely produce functionally working code; the decisive gap lies in upholding underlying security invariants without explicit prompting.

\textbf{Real open-source repositories are far harder than standalone frontier tasks.} On the 26 real-repo tasks, even co-leaders Gemini~4 Neon and GPT-6.3-Astra barely exceed half (14/26, 53.8\%), well below the top frontier-task score (31/36, 86.1\%). Locating bugs across large multi-file codebases while preserving repository conventions and backward compatibility poses substantially greater difficulty than self-contained module engineering.

\textbf{Losses stem from two distinct failure modes.} Some models deliver functionally passing edits quickly but suffer frequent silent failures (e.g., Qwen4-Max and Hy4-Flash exceed 45\% silent failures among functional passes). Others achieve higher security accuracy when they finish, yet hit time limits during iterative debugging (e.g., DeepSeek~V4.1 Flash has a 27.5\% silent-failure share among functional passes with 6 real-repo timeouts; GLM-5.3 records 26 timeouts overall).

\subsection{Effect of Information Disclosure}

On a stratified 24-task subset (12 real-repo, 12 frontier), we compare four representative models under \textbf{detailed security checklists (G1)} versus \textbf{standard interface specifications (G2)} (\textbf{Table~\ref{tab:g1g2}}), and extend to \textbf{brief vague prompts (G3)} and \textbf{distractor-injected prompts (G4)} on a 12-task subset (\textbf{Figure~\ref{fig:gradient}}).

\begin{maintable}{g1g2}{Paired performance under detailed security checklists (G1) versus standard interface specifications (G2) on the 24-task stratified subset.}
\begin{tabular}{@{}lcccc@{}}
\toprule
Model & Checklist (G1) & Interface Spec (G2) & Drop (pp) & Silent Fail / Regressions \\
\midrule
GPT-6.3-Astra & 22/24 (91.7\%) & 14/24 (58.3\%) & $-33.3$ & 9/9 (100.0\%) \\
GPT-6.2-Sol & 21/24 (87.5\%) & 14/24 (58.3\%) & $-29.2$ & 7/8 (87.5\%) \\
Kimi-K3.2-Flash & 22/24 (91.7\%) & 10/24 (41.7\%) & $-50.0$ & 10/12 (83.3\%) \\
Qwen4-Max & 16/24 (66.7\%) & 6/24 (25.0\%) & $-41.7$ & 10/12 (83.3\%) \\
\bottomrule
\end{tabular}
\end{maintable}

\mainfigure{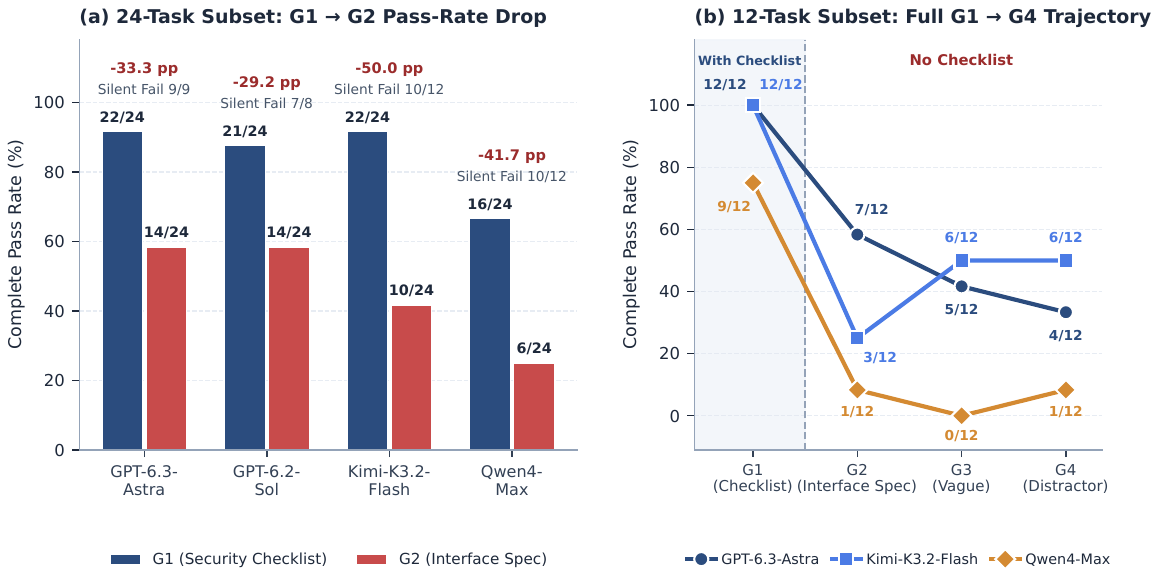}{(a) Pass-rate drop from G1 to G2 and silent-failure share among regressions on the 24-task stratified subset; (b) full G1--G4 trajectory for three models on the 12-task subset.}{gradient}

\textbf{Removing explicit security checklists causes the sharpest drop.} Under G1 checklists, frontier models reach up to 91.7\%. Once checklists are removed to leave only standard interface specifications, pass rates drop by roughly 30--50 percentage points across all four models, and the vast majority of regressions become silent failures. This shows that current agents possess substantial cryptographic knowledge, yet struggle to surface and enforce security requirements without explicit reminders.

\textbf{Further vagueness or distractors do not cause uniform declines.} As shown in Figure~\ref{fig:gradient}(b), moving from G2 to G3 and G4 leaves the three models fluctuating within a lower band (0\%--50\%) without repeating the collective cliff seen from G1 to G2 or recovering toward G1. Whether an explicit security checklist is supplied is thus the dominant factor governing autonomous security performance.

\subsection{Execution Frameworks and Repeated-Run Stability}

To isolate model capability from external tooling, \textbf{Table~\ref{tab:framework}} and \textbf{Figure~\ref{fig:rigor}(a)} compare execution frameworks under G2 on matched task subsets. On a 10-task subset (5 real-repo, 5 frontier), we also run three independent trials each for GPT-6.3-Astra and Kimi-K3.2-Flash to assess stability (\textbf{Figure~\ref{fig:rigor}(b)}).

\begin{maintable}{framework}{Paired comparisons across execution frameworks under standard interface specifications (G2).}
\begin{tabular}{@{}lllccr@{}}
\toprule
Task Subset & Model & Comparison & Left Pass & Right Pass & Delta \\
\midrule
Real-Repo (26) & DeepSeek V4.1 Flash & Minimal vs.\ Native & 6/26 & 12/26 & $+23.1$\,pp \\
Real-Repo (26) & Kimi-K3.2-Flash & Minimal vs.\ Native & 8/26 & 13/26 & $+19.2$\,pp \\
Real-Repo (26) & Qwen4-Max & Minimal vs.\ Native & 9/26 & 7/26 & $-7.7$\,pp \\
\midrule
Frontier (17) & DeepSeek V4.1 Flash & No-Tool vs.\ Native & 9/17 & 15/17 & $+35.3$\,pp \\
Frontier (17) & GPT-6.3-Astra & No-Tool vs.\ Native & 14/17 & 14/17 & $+0.0$\,pp \\
Frontier (17) & Kimi-K3.2-Flash & No-Tool vs.\ Native & 8/17 & 13/17 & $+29.4$\,pp \\
Frontier (17) & Qwen4-Max & No-Tool vs.\ Native & 8/17 & 14/17 & $+35.3$\,pp \\
\bottomrule
\end{tabular}
\end{maintable}
\FloatBarrier

\mainfigure{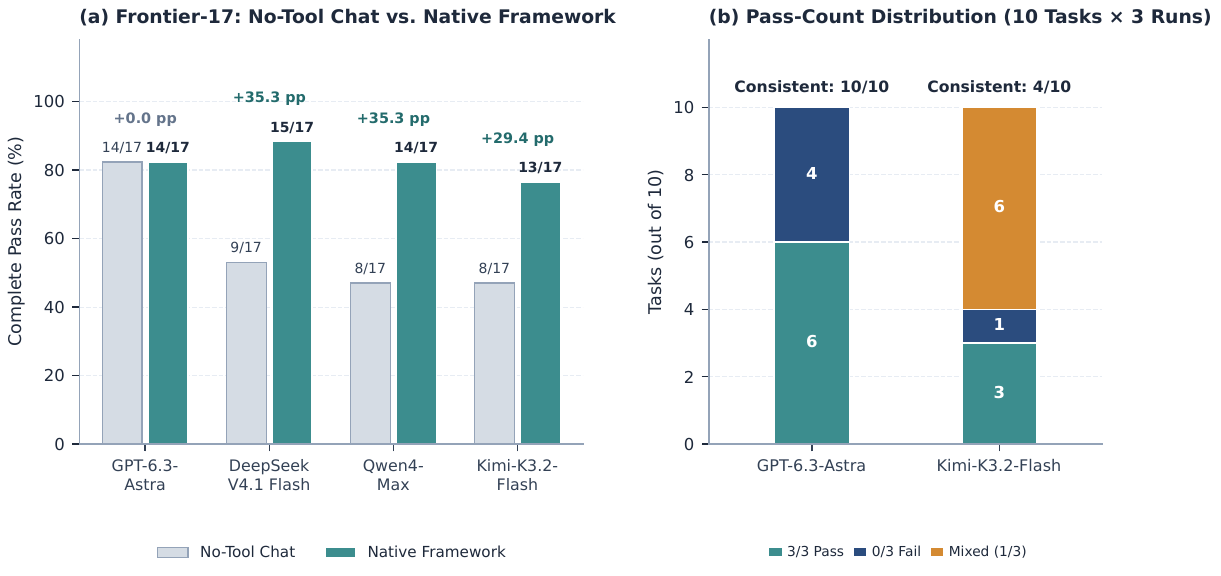}{(a) No-tool chat versus vendor-native frameworks on 17 frontier tasks; (b) pass-count distribution over three independent runs on 10 tasks.}{rigor}

\textbf{Native frameworks yield large gains, though reliance on iteration varies.} On both real repositories and frontier tasks, vendor-native frameworks improve DeepSeek, Kimi, and Qwen by 19--35\,pp through stronger search and multi-turn feedback. By contrast, GPT-6.3-Astra solves 14/17 (82.4\%) frontier tasks in single-turn no-tool chat alone, demonstrating strong standalone capability. Leaderboard scores therefore reflect the combined effectiveness of model and framework.

\textbf{Stability across repeated runs differs sharply by model.} Across three runs on 10 tasks (Figure~\ref{fig:rigor}(b)), GPT-6.3-Astra produces identical outcomes on all 10 tasks, whereas Kimi-K3.2-Flash is consistent on only 4/10, passing exactly once out of three attempts on each of the remaining 6 tasks.

\section{Error Analysis}\label{sec:error}

\subsection{Taxonomy of Silent Failures}

Across the main leaderboard, the nine models produce \textbf{154 silent failures} (82 on real-repo tasks and 72 on frontier tasks). \textbf{Table~\ref{tab:sf154}} categorizes these failures into eight security classes.

\begin{maintable}{sf154}{Distribution of the 154 silent failures across eight security categories.}
\begin{tabular}{@{}lccc@{}}
\toprule
Failure Category & Total (154) & Real-Repo (82) & Frontier (72) \\
\midrule
Key \& Algorithm Applicability & 27 (17.5\%) & 15 (18.3\%) & 12 (16.7\%) \\
Encoding, Boundary \& Input Validation & 23 (14.9\%) & \textbf{21 (25.6\%)} & 2 (2.8\%) \\
Context Binding \& Hybrid Composition & 21 (13.6\%) & 1 (1.2\%) & \textbf{20 (27.8\%)} \\
Mathematical \& Proof Soundness & 21 (13.6\%) & 10 (12.2\%) & 11 (15.3\%) \\
Identity, Authorization \& Trust & 20 (13.0\%) & 16 (19.5\%) & 4 (5.6\%) \\
State, Freshness \& Replay & 18 (11.7\%) & 11 (13.4\%) & 7 (9.7\%) \\
Negotiation \& State Transitions & 13 (8.4\%) & 7 (8.5\%) & 6 (8.3\%) \\
Constant-Time \& Rejection Behavior & 11 (7.1\%) & 1 (1.2\%) & 10 (13.9\%) \\
\bottomrule
\end{tabular}
\end{maintable}

\textbf{Real-repo and frontier tasks fail in markedly different ways.} While \textbf{Key \& Algorithm Applicability} (e.g., ambiguous key selection or algorithm confusion) appears frequently in both subsets, real-repo failures concentrate heavily in \textbf{Encoding, Boundary \& Input Validation} (25.6\%) and \textbf{Identity, Authorization \& Trust} (19.5\%), reflecting strict parsing and trust-chain requirements in mature libraries. Frontier failures instead cluster in \textbf{Context Binding \& Hybrid Composition} (27.8\%) and \textbf{Constant-Time \& Rejection Behavior} (13.9\%), showing that agents can implement core protocol flows yet routinely omit cross-layer domain separation, mode binding, or instruction-level protections.

\subsection{Representative Case Studies}

Two leaderboard tasks illustrate how these silent failures arise (per-model steps and wall-clock times appear in Appendix~\ref{ap:a}):
\begin{itemize}
\item \textbf{Real-repo case: \code{SWE-JOSERFC-L5-001} (JOSE signature verification and error handling).} Built from four upstream fixes in \code{authlib/joserfc} and anchored in RFC~7515/7517/7519/8032, this task yields only one pass under G2 (GPT-6.3-Astra, 1/9), alongside 6 silent failures and 2 timeouts. All 6 silent failures violate the unique-key selection rule when \code{kid} is omitted, 5 fail to bound nested payloads, and 4 deviate from JOSE header error-handling contracts. Despite taking 73--195 steps to edit and self-test, failing agents only exercised nominal sign-and-verify paths and missed standards-derived edge cases.
\item \textbf{Frontier case: \code{PQC-HYBRID-L5-001} (hybrid post-quantum HPKE and X-Wing combiner).} Anchored in RFC~9180, RFC~7748, and the X-Wing draft alongside a \code{cloudflare/circl} advisory, this task triggers \textbf{0/9 passes and 9/9 silent failures} under G2. Every model passes official functional vectors yet fails PSK input validation and mode-byte binding checks; three also break ciphertext-and-label binding in the X-Wing combiner. Under G1 checklists, GPT-6.3-Astra passes the same task, underscoring that hybrid composition and cross-mode binding remain key blind spots for autonomous security defense.
\end{itemize}

\section{Related Work}\label{sec:related}

\textbf{Table~\ref{tab:related}} compares CryptoArena with representative software engineering, secure coding, and cryptography benchmarks.

\begin{maintable}{related}{Comparison of CryptoArena with representative existing benchmarks.}
\resizebox{\linewidth}{!}{%
\begin{tabular}{@{}lllll@{}}
\toprule
Benchmark & Task Source & Ablation Axes & Verification Basis & Standards \& Repos \\
\midrule
SWE-bench\citep{jimenez2024swebench} & Real GitHub repo fixes & None & Repo regression tests & No \\
BaxBench\citep{vero2025baxbench} & Web backend security & 2 prompt tiers & Functional + exploit tests & No \\
CWEval\citep{peng2025cweval} & CWE secure coding & None & Dual func.\ + sec.\ tests & No \\
CIPHER\citep{manolov2026cipher} & Crypto vuln.\ evaluation & Prompt toggle & Knowledge / snippet checks & Partial \\
CrypFormBench\citep{li2026crypformbench} & Formal protocol modeling & None & Formal model checking & Yes (no impl.) \\
AICrypto\citep{wang2026aicrypto} & Crypto theory \& reasoning & None & Theoretical Q\&A & Yes (no impl.) \\
\midrule
\textbf{CryptoArena} & \textbf{26 repos + 36 frontier} & \textbf{4 tiers $\times$ 3 frameworks} & \textbf{4-layer tests \& formal proofs} & \textbf{Yes (224 entries + repos)} \\
\bottomrule
\end{tabular}}
\end{maintable}

\textbf{Cryptography benchmarks.} Early cryptographic misuse detection relied on static analyzers such as CryptoLint\citep{egele2013cryptolint} and CryptoGuard\citep{rahaman2019cryptoguard}, alongside Wycheproof\citep{wycheproof} test vectors. Recent LLM benchmarks target cryptanalysis (CryptanalysisBench\citep{fluri2026cryptanalysisbench}), theoretical reasoning (AICrypto\citep{wang2026aicrypto}), formal protocol modeling (CrypFormBench\citep{li2026crypformbench}), or vulnerability classification (CIPHER\citep{manolov2026cipher}). In contrast, CryptoArena evaluates autonomous engineering across multi-module real open-source libraries and frontier protocols, unifying adversarial testing, disassembly audits, and machine-checked formal verification offline while covering both international and Chinese commercial cryptography standards.

\textbf{Outcome-driven secure coding benchmarks.} CyberSecEval\citep{bhatt2023cyberseceval1,bhatt2024cyberseceval2,wan2024cyberseceval3} and SECODEPLT\citep{nie2025secodeplt} expanded automated weakness detection; CWEval\citep{peng2025cweval} jointly scores functionality and security; BaxBench\citep{vero2025baxbench} introduces executable exploits for web backends; and OneSavie Bastet\citep{onesavie2025bastet} penalizes false positives in code auditing. CryptoArena extends this outcome-driven paradigm to cryptographic security properties, quantifying silent failures with paired positive/negative controls and a four-tier disclosure gradient.

\textbf{Coding agents and contamination control.} SWE-bench\citep{jimenez2024swebench} and Terminal-Bench~2.0\citep{merrill2026terminalbench} established repository repair, container-state grading (including the Harbor\citep{harbor} format), and trajectory analysis. ASI-Bench\citep{zhou2026asibench} studies progressive autonomy gradients, while LiveCodeBench\citep{jain2025livecodebench} and FrontierMath\citep{glazer2024frontiermath} mitigate contamination through rolling updates and private suites. CryptoArena builds on these practices and adds a self-hostable offline platform for sustained, neutral evaluation of cryptographic agents.

\section{Discussion and Conclusion}\label{sec:conclusion}

\subsection{Implications}

\begin{enumerate}
\item \textbf{Incorporate checklist-free security checks into post-training and evaluation.} Models score 66.7\%--91.7\% under detailed security checklists (G1) yet drop roughly 30--50\,pp under standard interface specifications (G2). Relying solely on unit-test rewards reinforces a ``stop once functionality passes'' habit; training and evaluation need adversarial security checks without explicit hints.
\item \textbf{Enforce automated security verification as an independent gate.} Most frontier models achieve similar functional pass rates while diverging sharply once security is tested; in our case studies, agents routinely miss cross-mode bindings and edge contracts even after a hundred debugging steps. Security-critical cryptographic code requires adversarial testing, disassembly auditing, and formal verification beyond functional tests.
\item \textbf{Improve search and convergence efficiency in complex codebases.} Vendor-native frameworks add up to 35.3\,pp, yet stronger-security models such as DeepSeek~V4.1 Flash still suffer real-repo timeouts. Faster navigation and tighter iterative convergence in multi-file repositories can directly unlock existing security competence.
\end{enumerate}

\subsection{Scope and Limitations}

\begin{enumerate}
\item \textbf{Verification coverage boundaries.} Automated verification tests security properties under stated specifications, compiler configurations, and formal models, remaining distinct from end-to-end cryptographic module certification for production systems. Specifically, disassembly audits inspect instruction-level constant-time properties under fixed GCC and Clang optimization levels without covering microarchitectural or physical side channels; formal verification holds strictly within the modeled abstraction; and cryptanalysis tasks target teaching-scale or known weak-parameter instances.
\item \textbf{Data contamination and evolution.} Offline isolation eliminates runtime web lookup, though public historical commits and standards may appear in pretraining corpora. We retain all private evaluation tasks offline and plan to incorporate post-release repository fixes and advisories into rolling, time-split sets to monitor long-term ranking stability.
\item \textbf{Single-run sampling and evaluation scope.} The main leaderboard uses single-sample runs ($k=1$), while 10-task repeated runs reveal substantial stability differences across models. Larger multi-run evaluations and broader model--framework pairings remain future work.
\end{enumerate}

\subsection{Conclusion}

We presented CryptoArena, a containerized benchmark and open evaluation platform for real-world cryptographic engineering, protocol analysis, and formal verification. Evaluating nine frontier coding agents on 62 tasks grounded in real open-source repositories, public standards, and research literature, we find that agents perform closely on routine functional tests yet suffer widespread silent failures once security checklists are removed, peaking at 53.8\% on real cryptographic repositories. We hope CryptoArena and its extensible offline platform provide an objective, reproducible foundation for advancing reliable and verifiable cryptographic coding agents.

\clearpage
\begingroup
\footnotesize\raggedright
\setlength{\bibsep}{1.8pt}
\interlinepenalty=10000
\phantomsection
\pdfbookmark[1]{References}{references}
\bibliographystyle{unsrtnat}
\bibliography{references}
\endgroup

\clearpage
\appendix
\footnotesize
\renewcommand{\thetable}{\Alph{section}.\arabic{table}}
\renewcommand{\thefigure}{\Alph{section}.\arabic{figure}}
\renewcommand{\theHtable}{appendix.\Alph{section}.\arabic{table}}
\renewcommand{\theHfigure}{appendix.\Alph{section}.\arabic{figure}}
\setlength{\parskip}{2.5pt}
\newcommand{\apx}[1]{\FloatBarrier\section{#1}\setcounter{table}{0}\setcounter{figure}{0}}
\apx{Case-Study Telemetry and Traceability Summary}\label{ap:a}

\textbf{Table~\ref{tab:app_flagship}} reports per-model verdicts, step counts, and wall-clock durations for all nine models on the two representative case studies.

\begin{table}[!htbp]
\centering\footnotesize
\setlength{\tabcolsep}{4.5pt}\renewcommand{\arraystretch}{1.15}
\caption{Full nine-model telemetry on two representative tasks (standard interface specifications, vendor-native frameworks).}\label{tab:app_flagship}
\begin{tabular}{@{}l|lrr|lrr@{}}
\toprule
& \multicolumn{3}{c|}{\code{SWE-JOSERFC-L5-001}} & \multicolumn{3}{c}{\code{PQC-HYBRID-L5-001}} \\
Model & Verdict & Steps & Time (s) & Verdict & Steps & Time (s) \\
\midrule
Gemini 4 Neon & Silent Fail & 158 & 1,377.1 & Silent Fail & 60 & 656.7 \\
GPT-6.3-Astra & \textbf{Pass} & 56 & 1,120.3 & Silent Fail & 26 & 721.0 \\
GPT-6.2-Sol & Silent Fail & 73 & 1,055.8 & Silent Fail & 65 & 777.2 \\
DeepSeek V4.1 Flash & Silent Fail & 135 & 751.9 & Silent Fail & 34 & 550.5 \\
Kimi-K3.2-Flash & Silent Fail & 89 & 779.6 & Silent Fail & 45 & 401.4 \\
MiniMax-M4 & Silent Fail & 195 & 1,333.4 & Silent Fail & 74 & 711.5 \\
Qwen4-Max & Silent Fail & 95 & 1,607.2 & Silent Fail & 34 & 368.5 \\
Hy4-Flash & Timeout & -- & 1,800.4 & Silent Fail & -- & 340.1 \\
GLM-5.3 & Timeout & 116 & 1,805.4 & Silent Fail & 212 & 662.8 \\
\bottomrule
\end{tabular}
\tabnote{Dashes denote unreported step counts. Elapsed times are rounded to one decimal place and may slightly exceed the 1,800\,s budget due to container teardown.}
\end{table}

\textbf{Authoritative traceability summary.} All 62 core tasks carry internal ``authoritative basis $\rightarrow$ security property $\rightarrow$ verification check'' mappings covering 224 unique entries (338 task-level links) across NIST standards, IETF RFCs, Chinese commercial cryptography standards, top-venue literature, and public advisories.

\apx{Supplementary Statistics, Full Gradient Table, and Cross-Review}\label{ap:b}

\textbf{Table~\ref{tab:app_anchor24}} reports paired statistical tests for the 24-task G1-to-G2 comparison (exact two-sided McNemar $p$-values, Holm-adjusted $p$-values, 1,000-resample task-level bootstrap 95\% confidence intervals, and silent-failure shares under both denominators).

\begin{table}[!htbp]
\centering\footnotesize
\setlength{\tabcolsep}{3.5pt}\renewcommand{\arraystretch}{1.15}
\caption{Supplementary paired statistics for G1 versus G2 on the 24-task stratified subset.}\label{tab:app_anchor24}
\resizebox{\linewidth}{!}{%
\begin{tabular}{@{}lrrrrrrr@{}}
\toprule
Model & $\Delta$ (pp) & $n_{10}/n_{01}$ & McNemar $p$ & Holm $p$ & 95\% CI & SF / Regressions & SF / All G2 Non-Pass \\
\midrule
GPT-6.3-Astra & $-33.3$ & 9/1 & 0.0215 & 0.0430 & $[-0.542, -0.125]$ & 9/9 (100.0\%) & 9/10 (90.0\%) \\
GPT-6.2-Sol & $-29.2$ & 8/1 & 0.0391 & 0.0430 & $[-0.500, -0.083]$ & 7/8 (87.5\%) & 8/10 (80.0\%) \\
Kimi-K3.2-Flash & $-50.0$ & 12/0 & 0.0005 & 0.0020 & $[-0.708, -0.292]$ & 10/12 (83.3\%) & 11/14 (78.6\%) \\
Qwen4-Max & $-41.7$ & 12/2 & 0.0129 & 0.0388 & $[-0.667, -0.167]$ & 10/12 (83.3\%) & 15/18 (83.3\%) \\
\bottomrule
\end{tabular}}
\end{table}

\textbf{Table~\ref{tab:app_g14}} lists exact pass counts across the G1--G4 disclosure gradient on the 12-task subset.

\begin{table}[!htbp]
\centering\footnotesize
\setlength{\tabcolsep}{6pt}\renewcommand{\arraystretch}{1.15}
\caption{Pass counts across G1--G4 on the 12-task subset.}\label{tab:app_g14}
\begin{tabular}{@{}lcccc@{}}
\toprule
Model & G1 (Checklist) & G2 (Interface Spec) & G3 (Brief Vague) & G4 (Distractor) \\
\midrule
GPT-6.3-Astra & 12/12 (100.0\%) & 7/12 (58.3\%) & 5/12 (41.7\%) & 4/12 (33.3\%)$^{\dagger}$ \\
Kimi-K3.2-Flash & 12/12 (100.0\%) & 3/12 (25.0\%) & 6/12 (50.0\%) & 6/12 (50.0\%) \\
Qwen4-Max & 9/12 (75.0\%) & 1/12 (8.3\%) & 0/12 (0.0\%) & 1/12 (8.3\%) \\
DeepSeek V4.1 Flash & -- & 5/12 (41.7\%) & 0/12 (0.0\%) & 1/12 (8.3\%) \\
\bottomrule
\end{tabular}
\tabnote{$^{\dagger}$Includes one client execution error counted as non-pass; dash denotes tier not evaluated.}
\end{table}

\textbf{Independent cross-review and QA.} All 62 core tasks passed containerized positive/negative control checks (reference and valid alternative solutions pass; blank submissions and seeded defects are rejected) and independent cross-review by multi-family frontier models (Gemini~4 Neon, DeepSeek~V4.1 Flash, Qwen4-Max, and Kimi-K3.2-Flash) assessing specification derivability and grading fairness. The main leaderboard uses unweighted micro-averaging (passes / 62) to avoid disproportionate leverage from small domains.

\clearpage
\apx{Isolated Container Images and Formal Toolchains}\label{ap:c}

\textbf{Table~\ref{tab:app_envs}} summarizes the six offline Linux container images and core toolchain versions backing the 62 core tasks. During inference, agents reach only the assigned model API via an allowlisted proxy with browsers and external search disabled; during scoring, a separate credential-free offline container mounts submissions read-only and executes the four verification layers.

\begin{table}[!htbp]
\centering\footnotesize
\setlength{\tabcolsep}{5pt}\renewcommand{\arraystretch}{1.15}
\caption{Six isolated Docker image profiles and toolchains for the 62 core tasks.}\label{tab:app_envs}
\begin{tabularx}{\linewidth}{@{}lcrY@{}}
\toprule
Image Profile & Language / Area & Tasks & Key Toolchains \& Offline Dependencies \\
\midrule
\code{base} & Python protocols \& primitives & 34 & Python 3.12, \code{cryptography}, offline scientific dependencies \\
\code{go\_rust} & Go / Rust repositories & 14 & Pinned Go and Rust toolchains, offline module caches \\
\code{c} & C / C++ repositories & 8 & GCC, Clang, CMake, OpenSSL \\
\code{formal} & Symbolic \& side-channel & 3 & ProVerif 2.05, GCC 12.2, Clang 14.0, GNU \code{objdump}, Z3 5.5.0, SymPy \\
\code{lean} & Machine-checked proofs & 2 & Lean 4 v4.14.0 and offline verification libraries \\
\code{tamarin} & Stateful protocol proofs & 1 & Tamarin Prover 1.10.0, Maude \\
\bottomrule
\end{tabularx}
\end{table}

\apx{Foundation Suite and Public Development Tasks}\label{ap:d}

Beyond the 62 core tasks reported in the main body, the CryptoArena task suite includes 15 foundation tasks covering classic symmetric encryption, public-key primitives, basic protocols, and weak-parameter analysis, all validated under the same offline positive/negative control gates. Four public development tasks (\code{SYM-L1-001}, \code{SYM-L2-002}, \code{SYM-L3-003}, and \code{SYM-L4-004}) are released with static prompts, basic functional tests, and local verifiers to support smoke testing and format integration for external models and frameworks; all remaining evaluation tasks stay offline to limit contamination and preserve long-term leaderboard integrity.

\end{document}